\documentclass[aps,prb,twocolumn,amsmath,nofootinbib,longbibliography,raggedbottom]{revtex4-2}

\usepackage{amsmath}

\usepackage{hyperref}

\usepackage{breqn}
\usepackage{bm}
\usepackage{graphicx}
\usepackage{cleveref}

\usepackage{natbib}
\usepackage{wasysym}

\renewcommand{\ln}{\mathrm{ln}}

\makeatletter
\let\cat@comma@active\@empty
\makeatother

\begin{document}

\title{Effective action of the $\Gamma$-subsystem of the Ising superconductor
%Effective action of 2D non-centrosymmetric superconductor with trigonal symmetry
}
\author{Artem F. Posadskii$^1$ and Andrew G. Semenov$^{1.2}$
}
\affiliation{$^1$I.E.Tamm Department of Theoretical Physics, P.N.Lebedev Physical Institute, 119991 Moscow, Russia\\
%$^2$P.L. Kapitza Institute for Physical Problems RAS, 119334, Moscow, Russia\\
$^2$National Research University Higher School of Economics, 101000 Moscow, Russia\\
}

\date{\today}
\begin{abstract}
We derive an effective action for the $\Gamma$-subsystem of an Ising superconductor that takes into account both triplet and singlet interactions. The action generalizes the previously used models, since the interaction in it is local in space. So it can be applied to weakly inhomogeneous systems and current states. The triplet pairing turns out to be dependent on the vector-potential $\boldsymbol{A}$ due to the gauge invariance, which may affect the system’s response. The criterion for the importance of the triplets against the singlets is derived from mean‑field equations. Fluctuation effects are also investigated. We found that the Bardasis-Schrieffer-like mode is present in this system. Frequency of this collective mode turns out to be lies below the superconducting gap, which gives hope for its observation in the experiment.
\end{abstract}
%\pacs{}
\maketitle

\section{Introduction}
The study of unconventional superconductors has been ongoing since the discovery of the phenomenon of superconductivity itself \cite{Mineev,Bauer}. In this paper we focus on recently discovered non-centrosymmetric superconducting monolayers $\text{NbSe}_2$ \cite{Xi}, $\text{MoS}_2$ \cite{Lu1,Costanzo}, $\text{WS}_2$ \cite{Lu2}, which are called Ising superconductors. It should be noted that some of the ideas developed in this work can also be generalized to other non-centrosymmetric materials. Ising superconductors are films that have some interesting properties due to their structural features like a very large critical in-plane magnetic field \cite{Xi} and possibility of coexistence of singlet and triplet pairing channels \cite{Ueda}.
%. For example, scientists note a very large critical in-plane magnetic field. Because of the small thickness of the monolayer, orbital effects do not contribute, and the only way the magnetic field can influence the electronic states is through the paramagnetic effect \cite{Xi}. 
%In addition, the strong spin-orbit coupling makes the superconducting state stable against the in-plane Zeeman field $B_{c}$. Because of the small thickness of the monolayer, orbital effects do not contribute, and the only way the magnetic field can influence the electronic states is through the paramagnetic effect. As a result, the in-plane critical field $B_{c}$ increases to values above the Pauli limit \cite{Xi}. 
%Also, due to structural features, singlet and triplet pairing \cite{Ueda} can coexist in them. 
But the nature of the superconducting state in these materials is still not fully understood. In a series of works \cite{Mazin1,Mazin2}, some information on the band structure and mechanisms of superconducting pairing was obtained using DFT (density functional theory) methods. The influence of an in-plane magnetic field and impurities was considered in works \cite{Khodas1,Khodas2,Kuzma}, and the spectral properties were considered in \cite{Belzig}. Despite some uncertainty about the nature of the superconducting phase, these materials are also being explored for other interesting effects: topological superconductivity \cite{Major,Top}, diode effect \cite{Dio,Dio2}, spin currents \cite{Bobk}.

The article is devoted to the construction of a gauge-invariant action of an Ising superconductor and its analysis. This approach allows us to go beyond the mean-field approximation and show what the fluctuation effects lead to. When deriving, we rely on the most general conditions, such as minimal coupling and symmetries of the system. The resulting model should contain basic non-centrosymmetric properties and at the same time be sufficiently simple. Action should include singlet and triplet pairings, and it is necessary to take into account the locality of these interactions. 

We start with a description of the physics of Ising superconductors in section \eqref{IS}, where we provide the necessary introduction. Next, in section \eqref{GIH}, we consider the Hamiltonian of interacting electrons. The gauge invariance of pairing interactions is discussed. In section \eqref{EAS} 
from Hamiltonian we obtain the action in real space, integrating over electron degrees of freedom. In general, the triplet interaction in it depends on the vector potential $\boldsymbol{A}$. Analyzing mean-field equations in section \eqref{ASCE}, we see that, in general, their solution is a singlet with a small fraction of triplet pairs. For some approximation the triplet order parameter becomes zero, but, as will be seen later, it still retains some noncentrosymmetric features of the system. Since an Ising superconductors are two-dimensional materials, it is necessary to pay attention to the role of fluctuations in their behavior. In the first part of section \eqref{SD} we expand the action in powers of small vector-potential $\boldsymbol{A}$ to obtain a superfluid density from the quadratic term. In the second part we expand the action into a series in deviations of the order parameters from their mean-field values and obtain the collective modes of system. Finally, we discuss the obtained results in section \eqref{D} "Discussion".

\section{Ising superconductors}\label{IS}

Most of the currently known Ising superconductors are monolayers of transition metal dichalcogenides (TMDs) \cite{Ovchinnikov}. These are layered van der Waals semiconducting materials with the chemical formula $\text{MX}_{2}$, where $\text{M}$ is a transition metal ($\text{Mo,W,}$ etc.) of groups 4-10, and $\text{X}$ is a chalcogen ($\mathrm{Se,S,\mathrm{Te}}$, etc.) of group 16. The monolayer in $2\text{H}$-phase forms a hexagonal lattice similar to graphene, but with two inequivalent sublattices, which breaks inversion symmetry.

\textit{Ising superconductors} are non-centrosymmetric superconducting monolayers of TMDs in the $2\text{H}$ phase that have in-plane mirror symmetry \cite{Khodas1}. Although there is no parity, the in-plane mirror symmetry restricts the crystal electric field to the in-plane directions, so that the spin-orbit coupling points in the direction of the $c$ axis orthogonal to plane\footnote{This is true if the system does not lie on a substrate. Otherwise, a Rashba-type spin-orbit coupling \cite{Smidman} also occurs.}. Due to this unique form of the spin-orbit coupling, a strong spin-valley locking emerges, i.e. each of the split contours at the Fermi level is assigned its own spin value\footnote{The projection of the spin onto any axis is not a conserved quantity, therefore the quantum number "spin"\ is understood as the average value of the projection of the spin onto the selected axis \cite{Yip}.}. For this reason, such a superconducting state is often called Ising superconductivity or protected Zeeman superconductivity.

\begin{figure}
    \includegraphics[width=0.45\textwidth]{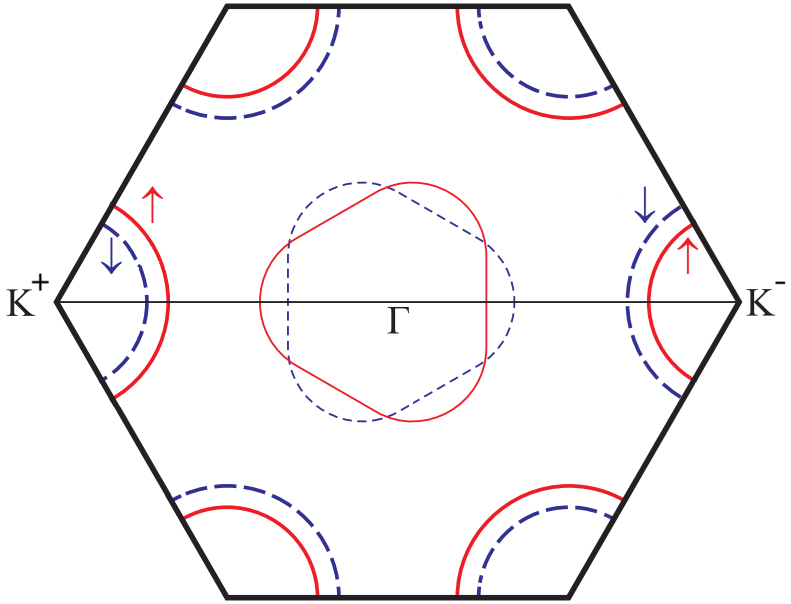}
    \caption{Brillouin zone of an Ising superconductor. It contains three valleys called $\Gamma$, $K^{+}$, and $K^{-}$. The Fermi contours for the spin-up (spin-down) states are shown as solid (dashed) lines.}
    \label{fig:1}
\end{figure}

The first Brillouin zone has the form of a regular hexagon (see fig. \ref{fig:1}). The Bloch states $\left|\boldsymbol{p},\uparrow\right\rangle$, $\left|\boldsymbol{p},\downarrow\right\rangle$ are determined by the momentum in the $\boldsymbol{p}$ plane and the spin direction along the $c$ axis. The Fermi level intersects the valence band several times. The resulting contours forms the central $\Gamma$ valley which may be missing and two $K^{\pm}$ valleys related by time-reversal symmetry. The spin-orbit coupling leads to the removal of spin degeneracy in the electron bands everywhere except six lines connecting the center to the midpoints of the sides of Brillouin zone. This effect is especially strong in the valence band, where the spin splitting values vary from $0.15$ eV to $0.46$ eV in the vicinity of the $K^{\pm}$ points, and the splitting in the vicinity of the $\Gamma$ point is at least an order of magnitude smaller \cite{Matsuoka}. In both cases the splitting is small compared with the Fermi energy $\frac{\Delta_{\text{so}}}{E_F}\ll 1$ \cite{Mazin2,Zhu,Fai}.

The pairing mechanism in such materials is not fully understood. Recent studies indicate that spin fluctuations may play a significant role in addition to phonons. However, in this article we do not discuss the mechanisms of superconductivity in detail and refer the reader to the relevant articles \cite{Mazin2}. When constructing an effective interaction, we rely on the symmetry properties of the system. First, pairing can only occur between time-reversed states. Therefore, we exclude the pairing of electrons from the $K^{\pm}$ valleys with electrons from the $\Gamma$ valley. This is different from some other models \cite{Mazin2,Kuzma}. Second, the pairing potential must have the symmetry of the crystal lattice. In the case of $\mathrm{NbSe}_{2}$, this is the $D_{3h}$ group.

As a result, the three valleys in the Brillouin zone are divided into two electron subsystems. The first corresponds to the $K^{\pm}$ valleys. It consists of two valleys of free electrons, each of which is split due to the spin-orbit coupling. Between the valleys, electrons with opposite spins pair. Its analysis was carried out in the article \cite{Semenov}. The second subsystem is a valley around the $\Gamma$ point. It is also split by spin, and electrons also pair in it. Although many works on Ising superconductors do not take the $\Gamma$ valley into account, its role is ambiguous. Some studies, for example, indicate that in the ballistic regime it can play a significant role in transport properties \cite{PhysRevB.88.045416}.

To be precise, the subsystems $\Gamma$ and $K^{\pm}$ are not independent. The Coulomb interaction between electrons leads to mixing of their degrees of freedom. Fluctuations of the phase of the order parameter lead to the formation of plasmon excitations, which they can exchange \cite{Semenov}. One can also note transitions between valleys due to scattering, etc.

Nevertheless, we focus only on $\Gamma$ subsystem. Therefore, our model is very simplified. We do this because, firstly, it provides a transparent description of the basic physics of such two-dimensional non-centrosymmetric systems. Secondly, the collective modes we found do not relate only to Ising superconductors. Such materials provide a possible, but not unique, platform for their observation. Other non-centrosymmetric 2D or 3D superconductor can, in principle, exhibit similar collective physics. Therefore, the proposed model can potentially be applied to some other materials.

Under normal conditions, transition metal dichalcogenide monolayers in the $2$H phase can have either one or both subsystems at Fermi level. An approximate form of their band structures can be found in \cite{Ponomarenko}. It can be seen that in some materials valence band maximum at $\Gamma$ and $K^{\pm}$ points are very close. This offers the possibility of directly probing the role of $\Gamma$ valley. There are several ways to remove one of the subsystems from the Fermi level. The first is gating. It can be used to "change" the Fermi level so that the subsystem $\Gamma$ leaves or appear in the valence band. The second method is tension. It is numerically shown in \cite{WonSeokYun} that stretching strongly affects the shape of the spectra in the Brillouin zone. There are also experiments where this is realised \cite{Rosati,Conley}. Due to the restructuring of the band structure, the energy of direct %$\text{K}\text{K}^{\prime}$
excitons turns out to be higher than the energy of indirect %$\text{K}\Gamma^{\prime}$
excitons for strains of approximately  $\apprge 0.7\% $. This indicates that the valence-band maximum at $\Gamma-$point can lie higher than the valence-band maximum at $\text{K}-$point. With such manipulations, it is possible to obtain a system with or without the $\Gamma$ valley and thereby investigate its role in the physics of system.\\

\section{The Gauge invariant Hamiltonian}\label{GIH}

Gauge invariance is necessary to obtain physically meaningful results related to the effects of the electromagnetic field. This is especially true for superconductivity due to the features of the interaction of the electromagnetic field with such a system \cite{Watanabe}. This manifests itself in linear and nonlinear responses and can affect collective modes. Accordingly, for a correct description, it is necessary to use a gauge invariant Hamiltonian.

The model Hamiltonian of $\Gamma$-subsystem consists of four parts:
\begin{equation}
    \hat{H}=\hat{H}_{0}+\hat{H}_{\text{int}}+\hat{H}_{\mathrm{ions}}+\hat{H}_{\text{EM}}.
    \label{H}
\end{equation}
$\hat{H}_{0}$ describes the normal state, $\hat{H}_{\text{int}}$ describes a pairing interaction leading to superconductivity, $\hat{H}_{\text{ions}}$ is the contribution of the scalar ion field, $\hat{H}_{\text{EM}}$ represents the contribution of the electromagnetic field. 

In the absence of an electromagnetic field, $\hat{H}_{0}$ is the sum of the kinetic energies of the electrons measured relative to Fermi level and the spin-orbit coupling and has the form:
\begin{equation}
    \hat{H}_{0}=\int d\boldsymbol{r}\sum_{\alpha,\beta}\hat{\psi}_{\alpha}^{+}\left(\boldsymbol{r}\right)\left(\xi_{\widehat{\boldsymbol{p}}}\sigma_{0}+\gamma_{\widehat{\boldsymbol{p}}}\sigma_{z}\right)_{\alpha,\beta}\hat{\psi}_{\beta}\left(\boldsymbol{r}\right)
\end{equation}
where $\widehat{\boldsymbol{p}}=-i\nabla_{\boldsymbol{r}}$ is the momentum operator, $\hat{\psi}_{\alpha}^{+}\left(\boldsymbol{r}\right)$, $\hat{\psi}_{\alpha}\left(\boldsymbol{r}\right)$ are creation and annihilation operators of an electron at position $\boldsymbol{r}$ with spin $\alpha\in\left\{ \uparrow,\downarrow\right\} $. $\xi_{\boldsymbol{p}}=\frac{\boldsymbol{p}^{2}}{2m}-E_{F}$ is the free-electron dispersion measured from the Fermi level, $\gamma_{\boldsymbol{p}}$ is the spin-orbit coupling, $\sigma_{i}$ are Pauli matrices in the spin space, $\boldsymbol{p}$ is the momentum of the electron. In Ising superconductors, the spin-orbit coupling is directed orthogonally to the plane, as mentioned earlier. The exact form of it is unknown. The only thing known about it is that it satisfies lattice symmetries. Therefore, different models can be used to describe it.

As a model we take $\gamma_{\boldsymbol{p}}=\Delta_{\mathrm{so}}\sqrt{2}\frac{p_{1}\left(p_{1}^{2}-3p_{2}^{2}\right)}{p_{F}^{3}}$. This is the simplest nontrivial polynomial that is invariant with respect to the group $D_{3h}$.
%As one of the simplest models, we can take \cite{Khodas1} $\gamma_{\boldsymbol{p}}=\Delta_{\mathrm{so}}\sqrt{2}\cos\left(3\varphi_{\boldsymbol{p}}\right)$, where $\varphi_{\boldsymbol{p}}$ is the polar angle of the momentum vector $\boldsymbol{p}$. However, we know that in reality the spin-orbit coupling is much more complex and should depend not only on the angle, but also on the magnitude of the momentum. A simple model that contains both variables can be taken as, for example: $\gamma_{\boldsymbol{p}}=\frac{\Delta_{\mathrm{so}}\sqrt{2}}{p_{F}^{3}}p_{1}\left(p_{1}^{2}-3p_{2}^{2}\right)$. This is a first invariant with respect to the group $D_{3h}$ in the expansion near the Fermi energy \cite{Andor}. 
The presence of an electromagnetic field leads to the appearance of minimal coupling. However, replacing $\boldsymbol{p}\rightarrow\boldsymbol{p}-e\boldsymbol{A}$ breaks the self-conjugacy and trigonal symmetry of the operator. %For example, for $\gamma_{\boldsymbol{p}}=\frac{\Delta_{\mathrm{so}}\sqrt{2}}{p_{F}^{3}}p_{1}\left(p_{1}^{2}-3p_{2}^{2}\right)$ 
To fix this, in addition to replacing, we also symmetrize the expression:
\begin{equation}
    \gamma_{\widehat{\boldsymbol{P}}}=\frac{\Delta_{\mathrm{so}}\sqrt{2}}{p_{F}^{3}}\left(\widehat{P}_{1}^{3}-\widehat{P}_{1}\widehat{P}_{2}^{2}-\widehat{P}_{2}\widehat{P}_{1}\widehat{P}_{2}-\widehat{P}_{2}^{2}\widehat{P}_{1}\right),
\end{equation}
where $\widehat{\boldsymbol{P}}=\widehat{\boldsymbol{p}}-e\boldsymbol{A}$
%, $\widehat{P}_{l_{1}}=\widehat{P}_{1}$, $\widehat{P}_{l_{2}}=-\frac{1}{2}\left(\widehat{P}_{1}-\sqrt{3}\widehat{P}_{2}\right)$, $\widehat{P}_{l_{3}}=-\frac{1}{2}\left(\widehat{P}_{1}+\sqrt{3}\widehat{P}_{2}\right)$. $\left\{ \ldots\right\}_{\text{sym}}$ is symmetrization, i.e. the sum of all possible permutations of $l_1$, $l_2$, $l_3$ without normalizing factor. We choose such combinations because they are simply transformed when rotated by $\frac{2\pi k}{3}$. 
Such an operator is Hermitian and invariant with respect to rotations by $\frac{2\pi k}{3}$.

Taking into account the above and adding a scalar potential $\phi$, we obtain that $\hat{H}_{0}$ in the presence of an electromagnetic field has the form:
\begin{equation}
    \begin{split}
    \hat{H}_0\left(A\right)
    &= \int d\boldsymbol{r}
        \sum_{\alpha,\beta}
        \hat{\psi}_{\alpha}^{+}\left(\boldsymbol{r}\right)
    \\
    &\quad \times
        \left(\left(\xi_{\widehat{\boldsymbol{P}}}+e\phi_{\boldsymbol{}}\left(\boldsymbol{r}\right)\right)\sigma_{0}+\gamma_{\widehat{\boldsymbol{P}}}\sigma_{z}\right)_{\alpha,\beta}
        \hat{\psi}_{\beta}\left(\boldsymbol{r}\right),
    \end{split}
\end{equation}
where $A=\left(\boldsymbol{A},\phi\right)$.

The second term in Hamiltonian describes the attraction of electrons. We assume that in momentum space it has the form of a BCS-type pairing:
\begin{widetext}
\begin{equation}
    \hat{H}_{\text{int}}=\frac{1}{2}\sum_{\boldsymbol{p},\boldsymbol{p}^{\prime},\boldsymbol{q},\alpha_{i},\beta_{i}}\hat{c}_{\alpha_{1},\boldsymbol{p}+\frac{\boldsymbol{q}}{2}}^{+}\hat{c}_{\alpha_{2},-\boldsymbol{p}+\frac{\boldsymbol{q}}{2}}^{+}V_{\beta_{1},\beta_{2}}^{\alpha_{1},\alpha_{2}}\left(\boldsymbol{p},\boldsymbol{p}^{\prime}\right)\hat{c}_{\beta_{2},-\boldsymbol{p}^{\prime}+\frac{\boldsymbol{q}}{2}}\hat{c}_{\beta_{1},\boldsymbol{p}^{\prime}+\frac{\boldsymbol{q}}{2}}.
\label{int}
\end{equation}
\end{widetext}
Here $\hat{c}_{\alpha,\boldsymbol{p}}^{+},\hat{c}_{\alpha,\boldsymbol{p}}^{}$ are creation and annihilation operators of an electron with momentum $\boldsymbol{p}$ and spin $\alpha$ and \begin{equation}
    \begin{aligned}
        c_{\alpha,\boldsymbol{p}}=\int d\boldsymbol{r}\psi_{\alpha}\left(\boldsymbol{r}\right)e^{-i\boldsymbol{p}\boldsymbol{r}},\\
        c_{\alpha,\boldsymbol{p}}^{+}=\int d\boldsymbol{r}\psi_{\alpha}^{+}\left(\boldsymbol{r}\right)e^{i\boldsymbol{p}\boldsymbol{r}}.
    \end{aligned}
\end{equation} 
We take the pairing interaction $V$ to be independent of the center-of-mass momentum of the Cooper pair $\boldsymbol{q}$, assuming that $\boldsymbol{q}$ is small enough and therefore has little effect on the pairing mechanism. The potential $V$ has the properties
\begin{align}%\label{eq:int}
    V_{\beta_{1},\beta_{2}}^{\alpha_{1},\alpha_{2}}&\left(\boldsymbol{p},\boldsymbol{p}^{\prime}\right)  = -V_{\beta_{1},\beta_{2}}^{\alpha_{2},\alpha_{1}}\left(-\boldsymbol{p},\boldsymbol{p}^{\prime}\right)=\notag  \\
    & =-V_{\beta_{2},\beta_{1}}^{\alpha_{1},\alpha_{2}}\left(\boldsymbol{p},-\boldsymbol{p}^{\prime}\right)=V_{\alpha_{2},\alpha_{1}}^{\beta_{2},\beta_{1}}\left(\boldsymbol{p}^{\prime},\boldsymbol{p}\right). 
\end{align}

%If system has a certain spatial parity, the wave function of the electron pair is either an even or an odd function of coordinates. Mixed states are forbidden in this case, since they do not satisfy symmetry conditions. If symmetry of system does not include spatial inversion, then this prohibition is lifted, and both singlet and triplet pairing channels can exist simultaneously.
%В случае, если система обладает определённой пространственной чётностью, волновая функция пары электронов является либо чётной, либо нечётной функцией координат. Смешанные состояния в этом случае запрещены, поскольку не удовлетворяют условиям симметрии. Если же симметрия системы не включает в себя пространственную инверсию, то этот запрет снимается, и в системе могут одновременно существовать и синглетные, и триплетные каналы спаривания.
%
%In general, the Hamiltonian includes one singlet channel ($s=0$) and three triplet channels ($s=-1,0,1$). Here, $s$ is a spin projection of pair of electrons. We will focus on singlets and triplets with zero spin projection. We exclude triplet channels with non-zero spin projection from consideration, since they can be treated similarly. Note also that a non-zero order parameter in these channels appears only in the presence of a magnetic field. 

If the system possesses a spatial inversion, the wave function of the electron pair is either an even or an odd function of coordinates. Consequently, only one type of pairing can be realized, meaning singlet and triplet pairings are mutually exclusive %: if the order parameter of one pairing is nonzero, then the other is necessarily zero 
\cite{Mineev}. If symmetry of system does not include spatial inversion, then this restriction is lifted, and both singlet and triplet order parameters can exist simultaneously. In general, the Hamiltonian includes one singlet channel ($s=0$) and three triplet channels ($s=-1,0,1$). Here, $s$ is a spin projection of a pair of electrons. We consider only two pairing channels compatible with the crystal symmetry, namely singlets and triplets with zero spin projection. Triplet channels with non-zero spin projection also can present in the system. However, it is clear from the symmetry that without a magnetic field, their order parameters are zero in mean-field approximation \cite{Khodas1,Khodas2}. Therefore, we consider the pairing potential in form:
\begin{align}%\label{eq:int}
    V_{\beta_{1}^{}\beta_{2}^{}}^{\alpha_{1}\alpha_{2}}&\left(\boldsymbol{p},\boldsymbol{p}^{\prime}\right)  = -v_{s}\left[i\sigma_{y}\right]_{\alpha_{1}\alpha_{2}}\left[i\sigma_{y}\right]_{\beta_{1}^{}\beta_{2}^{}}^{*}\notag  \\
    & -v_{t}\widetilde{\gamma}_{\boldsymbol{p}}\widetilde{\gamma}_{\boldsymbol{p}^{\prime}}\left[\sigma_{x}\right]_{\alpha_{1},\alpha_{2}}\left[\sigma_{x}\right]_{\beta_{1}^{},\beta_{2}^{}}^{*}, 
    \label{eq:int}
\end{align}
where $v_{s\left(t\right)}>0$ correspond to attraction. We take %$\widetilde{\gamma}_{\boldsymbol{p}}=\sqrt{2}\cos\left(3\varphi_{\boldsymbol{p}}\right)$ or
$\widetilde{\gamma}_{\boldsymbol{p}}=\sqrt{2}\frac{p_{1}\left(p_{1}^{2}-3p_{2}^{2}\right)}{p_{F}^{3}}$. 
%These functions are the same as in the spin-orbit coupling. However, i
It should be noted that triplet interaction and spin-orbit coupling can depend on momentum in different ways, in general. In the singlet channel, we consider only the isotropic case, since the interactions occur at energies close to the Fermi level. To consider triplets, it is necessary to take into account their momentum dependence and trigonal lattice symmetries. This pairing model is similar to that used in the work \cite{Khodas1}. The Hamiltonian $\eqref{int}$ can be rewritten in real space as:
\begin{equation}
    \hat{H}_{\text{int}}=-v_{s}\int d\boldsymbol{r}\hat{\chi}_{s\boldsymbol{}}^{+}\hat{\chi}_{s\boldsymbol{}}-v_{t}\int d\boldsymbol{r}\hat{\chi}_{t\boldsymbol{}}^{+}\hat{\chi}_{t\boldsymbol{}}.
    \label{intrs}
\end{equation}
Singlets are defined by the expressions:
%\begin{equation}
%    \begin{aligned}
%        \hat{\chi}_{s\boldsymbol{}}=\frac{1}{\sqrt{2}}\left(\hat{\psi}_{\downarrow\boldsymbol{}}\hat{\psi}_{\uparrow\boldsymbol{}}-\hat{\psi}_{\uparrow\boldsymbol{}}\hat{\psi}_{\downarrow\boldsymbol{}}\right)
%        \\
%        \hat{\chi}_{s\boldsymbol{}}^{+}=\frac{1}{\sqrt{2}}\left(\hat{\psi}_{\uparrow\boldsymbol{}}^{+}\hat{\psi}_{\downarrow\boldsymbol{}}^{+}-\hat{\psi}_{\downarrow\boldsymbol{}}^{+}\hat{\psi}_{\uparrow\boldsymbol{}}^{+}\right).
%        \label{}
%    \end{aligned}
%\end{equation}

\begin{equation}
        \hat{\chi}_{s\boldsymbol{}}=\frac{1}{\sqrt{2}}\left(\hat{\psi}_{\downarrow\boldsymbol{}}\hat{\psi}_{\uparrow\boldsymbol{}}-\hat{\psi}_{\uparrow\boldsymbol{}}\hat{\psi}_{\downarrow\boldsymbol{}}\right),
        \label{}
\end{equation}

\begin{equation}
        \hat{\chi}_{s\boldsymbol{}}^{+}=\frac{1}{\sqrt{2}}\left(\hat{\psi}_{\uparrow\boldsymbol{}}^{+}\hat{\psi}_{\downarrow\boldsymbol{}}^{+}-\hat{\psi}_{\downarrow\boldsymbol{}}^{+}\hat{\psi}_{\uparrow\boldsymbol{}}^{+}\right).
        \label{}
\end{equation}

The first term in interaction \eqref{intrs} is gauge invariant because the phase factors cancel under a transformation of the fields
$\hat{\psi}_{\alpha}\rightarrow e^{i\frac{\theta}{2}}\hat{\psi}_{\alpha}$,
$\hat{\psi}_{\alpha}^{+}\rightarrow e^{-i\frac{\theta}{2}}\hat{\psi}_{\alpha}^{+}$. The second term corresponding to triplet interaction is much more complex. From \eqref{eq:int} it follows that in the absence of an electromagnetic field the triplets have the form:
\begin{equation}
    \begin{gathered}
        \hat{\chi}_{t}=\frac{1}{4p_{F}^{3}}\hat{\psi}_{\uparrow}\left(\widehat{p}_{1}\left(\widehat{p}_{1}^{2}-3\widehat{p}_{2}^{2}\right)\hat{\psi}_{\downarrow}\right)
        \\        
        -\frac{1}{4p_{F}^{3}}\left(\widehat{p}_{1}\left(\widehat{p}_{1}^{2}-3\widehat{p}_{2}^{2}\right)\hat{\psi}_{\uparrow}\right)\hat{\psi}_{\downarrow}
        \\
        +\frac{1}{4p_{F}^{3}}3\left((\widehat{p}_{1}^{2}\hat{\psi}_{\uparrow})(\widehat{p}_{1}\hat{\psi}_{\downarrow})-(\widehat{p}_{1}\hat{\psi}_{\uparrow})(\widehat{p}_{1}^{2}\hat{\psi}_{\downarrow}\right)
        \\
        +\frac{1}{4p_{F}^{3}}3\left((\widehat{p}_{1}\hat{\psi}_{\uparrow})(\widehat{p}_{2}^{2}\hat{\psi}_{\downarrow})-(\widehat{p}_{2}^{2}\hat{\psi}_{\uparrow})(\widehat{p}_{1}\hat{\psi}_{\downarrow})\right)
        \\
        +\frac{1}{4p_{F}^{3}}6\left((\widehat{p}_{2}\hat{\psi}_{\uparrow})(\widehat{p}_{1}\widehat{p}_{2}\hat{\psi}_{\downarrow})-(\widehat{p}_{1}\widehat{p}_{2}\hat{\psi}_{\uparrow})(\widehat{p}_{2}\hat{\psi}_{\downarrow})\right).
        \label{triplets0}
    \end{gathered}
\end{equation}
For creation operator it is similar. 

Let us apply a gauge transformation of the fields $\hat{\psi}_{\alpha}\rightarrow e^{i\frac{\theta}{2}}\hat{\psi}_{\alpha}$,
$\hat{\psi}_{\alpha}^{+}\rightarrow e^{-i\frac{\theta}{2}}\hat{\psi}_{\alpha}^{+}$. In addition to the phase rotation $e^{\pm i\theta}$, this transformation generates additional terms that are linear in the phase gradient $\nabla_{\boldsymbol{r}}\theta$. Therefore, to make the expression \eqref{triplets0} gauge invariant, we need to add a term that explicitly depends on the vector potential $\boldsymbol{A}$, or, more precisely, on its gradient:
\begin{widetext}
\begin{equation}
    \begin{array}{c}
        \hat{\chi}_{t}=\frac{1}{4p_{F}^{3}}\left(\hat{\psi}_{\uparrow}(\widehat{p}_{1}\left(\widehat{p}_{1}^{2}-3\widehat{p}_{2}^{2}\right)\hat{\psi}_{\downarrow})-(\widehat{p}_{1}\left(\widehat{p}_{1}^{2}-3\widehat{p}_{2}^{2}\right)\hat{\psi}_{\uparrow})\hat{\psi}_{\downarrow}\right)
        \\
        +\frac{1}{4p_{F}^{3}}3\left((\widehat{p}_{1}^{2}\hat{\psi}_{\uparrow})(\widehat{p}_{1}\hat{\psi}_{\downarrow})-(\widehat{p}_{1}\hat{\psi}_{\uparrow,\boldsymbol{r}})(\widehat{p}_{1}^{2}\hat{\psi}_{\downarrow})\right)+\frac{1}{4p_{F}^{3}}3\left((\widehat{p}_{1}\hat{\psi}_{\uparrow})(\widehat{p}_{2}^{2}\hat{\psi}_{\downarrow})-(\widehat{p}_{2}^{2}\hat{\psi}_{\uparrow,\boldsymbol{r}})(\widehat{p}_{1}\hat{\psi}_{\downarrow})\right)
        \\
        +\frac{1}{4p_{F}^{3}}6\left((\widehat{p}_{2}\hat{\psi}_{\uparrow})(\widehat{p}_{1}\widehat{p}_{2}\hat{\psi}_{\downarrow})-(\widehat{p}_{1}\widehat{p}_{2}\hat{\psi}_{\uparrow})(\widehat{p}_{2}\hat{\psi}_{\downarrow})\right)
        \\
        +\frac{1}{4p_{F}^{3}}6ie\left(\nabla_{1}A_{2}+\nabla_{2}A_{1}\right)\left(\hat{\psi}_{\uparrow}(p_{2}\hat{\psi}_{\downarrow})-(p_{2}\hat{\psi}_{\uparrow})\hat{\psi}_{\downarrow}\right)
        \\
        -\frac{1}{4p_{F}^{3}}6ie\left(\nabla_{1}A_{1}-\nabla_{2}A_{2}\right)\left(\hat{\psi}_{\uparrow}(p_{1}\hat{\psi}_{\downarrow})-(p_{1}\hat{\psi}_{\uparrow})\hat{\psi}_{\downarrow}\right).
    \end{array}
\label{trip}
\end{equation}
\end{widetext}
For creation operator it is similar. From this it is clear:
\begin{enumerate}
    \item Such an expression transforms under a gauge transformation in the same way as singlets. Accordingly, this definition of triplets guarantees the gauge invariance of the triplet interaction.
    \item The constant vector potential does not affect the triplets.
    \item Such triplets are insensitive to a uniform magnetic field, since the corresponding vector potential can be removed by choosing a specific type of Coulomb gauge \cite{LL}:
    \begin{equation}
        \boldsymbol{A}=\frac{1}{2}\left[\boldsymbol{B}\times\boldsymbol{r}\right].
    \end{equation}
\end{enumerate}
It should be noted that this is not the only way to create gauge‑invariant triplet interaction, but it is the simplest one among those we have obtained.

Thus, even in the simplest model, trigonal symmetry leads to a dependence on the vector potential, the presence of which cannot be eliminated. As a consequence, triplet pairs must interact with the electromagnetic field, so the electrons respond to an external electromagnetic waves with a non‑zero wave vector. However, for some cases, the expression simplifies. Similar forms of interaction have been considered previously in the context of the quantum Hall effect in superfluids and superconductors \cite{Stone,Volovik}. However, the expressions in these works are much simpler: they contain only first-order derivatives and are not required to satisfy to more nontrivial symmetries. Here triplets contain third-order momentum and must be invariant under rotation by $\frac{2\pi k}{3}$. Therefore, the expression \eqref{trip} is much more complex.

The contribution of the scalar ion field is taken into account by the third term in the Hamiltonian:
\begin{equation}
    \hat{H}_{\mathrm{ions}}=-e\int d\boldsymbol{r}\hat{\phi}_{\boldsymbol{}}\left(\boldsymbol{r}\right)\rho_{i}\left(\boldsymbol{r}\right),
\end{equation}
where $\rho_{i\boldsymbol{}}\left(\boldsymbol{r}\right)$ is the ion density.

Fourth term $\hat{H}_{\mathrm{EM}}$ represents the contribution of the electromagnetic field. We use the Coulomb gauge, in which the scalar potential $\phi$ has no time dependence and is determined by the charge density distribution. Fluctuations of this field describe the electron–electron Coulomb repulsion, which must be taken into account because it significantly affects certain collective modes. The vector potential is transverse to the wave vector. We do not take the effects of transverse photons into account, since we assume that the current–current interaction can be neglected owing to the small geometric inductance of the system. We consider only the external vector potential $\boldsymbol{A}$, which is fixed by an external source. Its fluctuations are neglected. Although we do not study the effects of the magnetic field, the vector potential is necessary to maintain the gauge invariance of our model.

As a result, we obtained a gauge-invariant model of interaction that contains singlet and triplet pairing channels and electromagnetic field. Note that $\hat{H}_{\text{int}}$ is local in space, which generalizes the previously used models, and reproduces them in the mean-field approximation \cite{Khodas2}. Despite the complexity of the expressions for triplets, the terms containing the vector potential depend only on its gradient and, because of this, are small in long-wavelength limit. However, in general, such terms can affect the linear and nonlinear response.

\section{Action of $\Gamma$-subsystem}\label{EAS}
We study the behavior of the system at low frequencies and on long-wavelength. To describe it, we derive an effective action. The partition function of our system is represented as a path integral over fermionic coherent states and electromagnetic field:
\begin{equation}
    Z\propto\int\mathcal{D}\left(\psi,\psi^{+},\phi\right)e^{-S\left(\psi,\psi^{+},A\right)}
\end{equation}
with an action that involves electronic degrees of freedom and the electromagnetic field:
\[
    S\left(\psi,\psi^{+},\phi\right)=\int dx\sum_{\alpha}\psi_{\alpha}^{+}\partial_{\tau}\psi_{\alpha}
\]
\[
    +\int dx\sum_{\alpha,\beta}\hat{\psi}_{\alpha}^{+}\left(\xi_{\widehat{\boldsymbol{p}}-e\boldsymbol{A}}\sigma_{0}+\gamma_{\widehat{\boldsymbol{p}}-e\boldsymbol{A}}\sigma_{z}\right)_{\alpha,\beta}\hat{\psi}_{\beta}
\]
\begin{equation}
    -v_{s}\int dx\hat{\chi}_{s\boldsymbol{}}^{+}\hat{\chi}_{s\boldsymbol{}}-v_{t}\int dx\hat{\chi}_{t\boldsymbol{}}^{+}\hat{\chi}_{t\boldsymbol{}}+S_{\mathrm{ions}}\left(\phi\right)+S_{EM}\left(A\right)
\end{equation}
where $x=\left(\boldsymbol{r},\tau\right)$ and we use $\hat{\chi}_{t\boldsymbol{}}^{}$ and $\hat{\chi}_{t\boldsymbol{}}^{+}$ defined by \eqref{trip}. $S_{\mathrm{ions}}\left(\phi\right)$ and $S_{EM}\left(A\right)$ are terms in action corresponding to terms $\hat{H}_{\mathrm{ions}}$ and $\hat{H}_{\mathrm{EM}}$ in Hamiltonian. Here, the vector potential $\boldsymbol{A}$ is treated as an external, fixed field. 

Neglecting retardation effects, we consider the following form:
\begin{equation}
    S_{EM}=\frac{1}{2}\int d\left(\tau,\boldsymbol{x},\boldsymbol{y}\right)\phi_{\boldsymbol{}}\left(\boldsymbol{x},\tau\right)I\left(\boldsymbol{x}-\boldsymbol{y}\right)\phi_{\boldsymbol{}}\left(\boldsymbol{y},\tau\right).
    \label{SEM}
\end{equation}
where the kernel $I\left(\boldsymbol{x}-\boldsymbol{y}\right)$ describes the system's screening. $I\left(\boldsymbol{x}-\boldsymbol{y}\right)$ depends strongly on the environment. This system is two-dimensional, but electromagnetic field is not localized in a plane. Therefore, the environment affect the behavior of scalar potential in system. For example, it depends on whether the sample is placed in air or on a substrate. In the two extreme cases, the system is either well screened and characterized by an effective capacitance $I\left(\boldsymbol{x}-\boldsymbol{y}\right)=C\delta\left(\boldsymbol{x}-\boldsymbol{y}\right)$, or it is embedded in a long-range Coulomb field with $I_{\boldsymbol{q}}=\int d\boldsymbol{x}e^{i\boldsymbol{q}\boldsymbol{x}}I\left(\boldsymbol{x}\right)=\frac{\left|\boldsymbol{q}\right|}{2\pi}$. 

By decoupling the singlet and triplet pairing channels in \eqref{intrs} using the Hubbard–Stratonovich transformation \cite{Altland}, we introduce two complex fields $\Delta_{s}$, $\Delta_{t}$.

This transformation brings the partition function to the form
\begin{equation}
    Z\propto\int\mathcal{D}\left(\Psi,\Psi^{+},\Delta,\Delta^{+},\phi\right)\exp\left(-S\left(\Psi,\Psi^{+},\Delta,\Delta^{+},A\right)\right).
\end{equation}
where
\[
    S\left(\Psi,\Psi^{+},\Delta,\Delta^{+},A\right)=\frac{1}{2}\int dx\Psi_{}^{+}\left(-\mathcal{G}_{0}^{-1}+\boldsymbol{\Delta}_{}\right)\Psi_{}
\]
\begin{equation}
    +\int dx\left(\frac{\left|\Delta_{s}\right|^{2}}{2v_{s}}+\frac{\left|\Delta_{t}\right|^{2}}{2v_{t,}}\right)+S_{\mathrm{ions}}\left(\phi\right)+S_{EM}\left(A\right),
    \label{Action}
\end{equation}

\begin{equation}
    \begin{aligned}
        -\mathcal{G}_0^{-1}
        ={}&
        \bigl(
        \partial_\tau \tau_0 + ie\phi\,\tau_z
        \bigr)\sigma_0
        \\
        &+
        \xi_{\mathbf{p}-e\mathbf{A}\tau_z}\,\tau_z\sigma_0
        +
        \gamma_{\mathbf{p}-e\mathbf{A}\tau_z}\,\tau_0\sigma_z .
    \end{aligned}
\end{equation}

%\begin{equation}
    %\hspace{-1.0pt}
    %\begin{aligned}[c]
        %-\mathcal{G}_{0}^{-1}=\left(\partial_{\tau}\tau_{0}+ie\phi\tau_{z}\right)\sigma_{0} & \\[6pt]
        %+\xi_{\boldsymbol{p}-e\boldsymbol{A}\tau_{z}}\tau_{z}\sigma_{0}+\gamma_{\boldsymbol{p}-e\boldsymbol{A}\tau_{z}}\tau_{0}\sigma_{z} & ,
    %\end{aligned}
    %\quad
    %\hspace{-2.3pt}
    %\boldsymbol{\Delta}=\Delta\tau_{+}+\Delta^{+}\tau_{-},
%\end{equation}

\begin{equation}
    \boldsymbol{\Delta}=\Delta\tau_{+}+\Delta^{+}\tau_{-},
\end{equation}

\begin{equation}
    \text{ }\Delta_{}=\begin{pmatrix}0 & \Delta_{s}+\Delta_{t}\widetilde{\gamma}_{\boldsymbol{p}}\\
    -\Delta_{s}+\Delta_{t}\widetilde{\gamma}_{\boldsymbol{p}} & 0
    \end{pmatrix},
\end{equation}
and $\Psi=\begin{pmatrix}\psi_{\uparrow} & \psi_{\downarrow} & \psi_{\uparrow}^{+} & \psi_{\downarrow}^{+}\end{pmatrix}^{T}$, $\tau_{i}$ are Pauli matrices in the Nambu space, $\tau_{\pm}=\frac{1}{2}\left(\tau_{x}\pm i\tau_{y}\right)$. The imaginary unit before $\phi$ appears after decoupling the Coulomb interaction using the Hubbard–Stratonovich transformation.\\
After integrating out fields $\Psi,\Psi^{+}$, we obtain:
\begin{equation}
    Z\propto\int\mathcal{D}\left(\Delta,\Delta^{+},\phi\right)e^{-S_{\text{eff}}\left(\Delta,\Delta^{+},A\right)},
\end{equation}
\[
    S_{\text{eff}}\left(\Delta,\Delta^{+},A\right)=-\frac{1}{2}\mathrm{Tr}\ln\left(-\mathcal{G}_{0}^{-1}+\boldsymbol{\Delta}_{}\right)
\]
\begin{equation}
    +\int dx\left(\frac{\left|\Delta_{s}\right|^{2}}{2v_{s}}+\frac{\left|\Delta_{t}\right|^{2}}{2v_{t}}\right)+S_{\mathrm{ions}}\left(\phi\right)+S_{EM}\left(A\right).
    \label{EA1}
\end{equation}
The resulting expression now depends only on the order parameters and the electromagnetic field. In what follows, we analyze this effective action.

\section{Analysis of mean-field equations}\label{ASCE}

The absence of inversion symmetry in the system allows singlet and triplet pairing to coexist. Minimizing the action \eqref{Action}, or equivalently \eqref{EA1}, at $A=0$, we obtain the mean-field equations for the order parameters:
\begin{equation}
    \begin{array}{c}
        \Delta_{s}=v_{s}T\sum\limits _{p}\left(F_{\uparrow,\downarrow}\left(p\right)-F_{\downarrow,\uparrow}\left(p\right)\right),
        \\
        \Delta_{t}=v_{t}T\sum\limits_{p}\widetilde{\gamma}_{\boldsymbol{p}}\left(F_{\uparrow,\downarrow}\left(p\right)+F_{\downarrow,\uparrow}\left(p\right)\right),
    \end{array}
    \label{SelfCons}
\end{equation}
where $p=\left(\boldsymbol{p},\omega_{n}\right)$, $F_{\alpha_{1},\alpha_{2}}\left(p\right)$ is the anomalous Green's function in momentum space. The analysis of such equations for the Rashba-type spin-orbit coupling was previously carried out by Edelstein \cite{Edelshtein}. 

%In this section, we show how the choice of functions $\gamma_{\boldsymbol{p}}$ and $\widetilde{\gamma}_{\boldsymbol{p}}$ affects the solution of equations \eqref{SelfCons}. %In particular, the model, which is too simple, does not fully capture the physics associated with the absence of inversion symmetry in real materials. 
We start the analysis of \eqref{SelfCons} with a simple approximation. Near Fermi level we can write: 
\begin{equation}
    \frac{p_{1}\left(p_{1}^{2}-3p_{2}^{2}\right)}{p_{F}^{3}}\approx\cos\left(3\varphi_{\boldsymbol{p}}\right).
    \label{approx}
\end{equation}
Here $\varphi_{\boldsymbol{p}}$ is the polar angle of the momentum vector $\boldsymbol{p}$. Using this approximation, we linearize the mean-field equations near the critical temperature. We obtain that $\Delta_{s}$ and $\Delta_{t}$ are decoupled in linear order. The critical temperature is singlet critical temperature at $v_{s}>v_{t}$:
\begin{equation}
    \begin{aligned}
        T_{c,s}=\frac{2\omega_{D}e^{\gamma}}{\pi}\exp\left(-\frac{1}{2v_{s}N_{0}}\right)
    \end{aligned},
    \label{CTSM}
\end{equation}
where $\gamma$ is Euler's constant, $\omega_{D}$ is the Debye energy, $N_{0}=\frac{m}{2\pi}$ is the density of states. One might expect that the singlet order parameter appears first at $T_{c,s}$, and then the triplet one at some other lower temperature. However, it follows from equations \eqref{SelfCons} that the nonlinear coupling does not generate a nonzero triplet order parameter. It turns out that the mean-field equations have solutions with only zero triplet, even though $v_{t}\neq 0$. 

For verification, we also analyzed the free energy $F$ of the superconductor. An analysis of its expansion to second order near the extrema showed that as temperature decreases below $T_{c,s}$, a purely singlet solution first appears, then at $T_{c,t}=\frac{2\omega_{D}e^{\gamma}}{\pi}\exp\left(-\frac{1}{2v_{t}N_{0}}\right)$ a purely triplet saddle-point solution appears. Thus, a solution with a non‑zero triplet order parameter exists, but it is not stable.

It turns out that simplifying the spin-orbit and triplet interaction models too much leads to the fact that the mean-field equations do not differ fundamentally from the equations for a centrosymmetric system. To capture singlet-triplet
coexistence, it is necessary to retain the dependence on the momentum magnitude.

We return to the expression $\gamma_{\boldsymbol{p}}=\Delta_{\mathrm{so}}\sqrt{2}\frac{p_{1}\left(p_{1}^{2}-3p_{2}^{2}\right)}{p_{F}^{3}}$. Then $\Delta_{s}$ and $\Delta_{t}$ are weakly coupled to linear order:
\begin{equation}
    \begin{pmatrix}
        \left(1-2v_{s}J_{0}\right) & 2v_{s}\frac{3}{2}\frac{\Delta_{\text{so}}}{E_F} J_{0}\\
        2v_{t}\frac{3}{2}\frac{\Delta_{\text{so}}}{E_F} J_{0} & \left(1-2v_{t}J_{0}\right)
    \end{pmatrix}
    \begin{pmatrix}
        \Delta_{s}\\
        \Delta_{t}
    \end{pmatrix}=
    \begin{pmatrix}
        0\\
        0
    \end{pmatrix},
    \label{CCSM}
\end{equation}
where $J_{0}=N_{0}\int\limits_{0}^{\frac{\omega_{D}}{2T}}\frac{dx}{x}\tanh x$. Shift of the critical temperature due to Ising-type spin-orbit coupling is of order $\left(\frac{\Delta_{\text{so}}}{E_F}\right)^2$ \cite{Smidman}. It is important to note that the order parameters are coupled for arbitrarily small $\frac{\Delta_{\text{so}}}{E_F}$. From \eqref{CCSM} we obtain:
\begin{equation}
    \frac{\Delta_{t}}{\Delta_{s}}=-\frac{\frac{v_{t}}{v_{s}}}{1-\frac{v_{t}}{v_{s}}}\frac{3}{2}\frac{\Delta_{\text{so}}}{E_F}.
    \label{T/S}
\end{equation}
And here we see the criterion of applicability of the approximation \eqref{approx}. The linear relation \eqref{T/S} contains the ratio $\frac{\Delta_{\text{so}}}{E_F}$ to $1-\frac{v_{t}}{v_{s}}$. So the approximation is valid for $\frac{\Delta_{\text{so}}}{E_F}\ll1-\frac{v_{t}}{v_{s}}$. At not so close coupling constants condensate is mainly singlet, so triplets can be considered a small correction. 

\begin{figure*}
    \centering
    \includegraphics[width=1.0\textwidth]{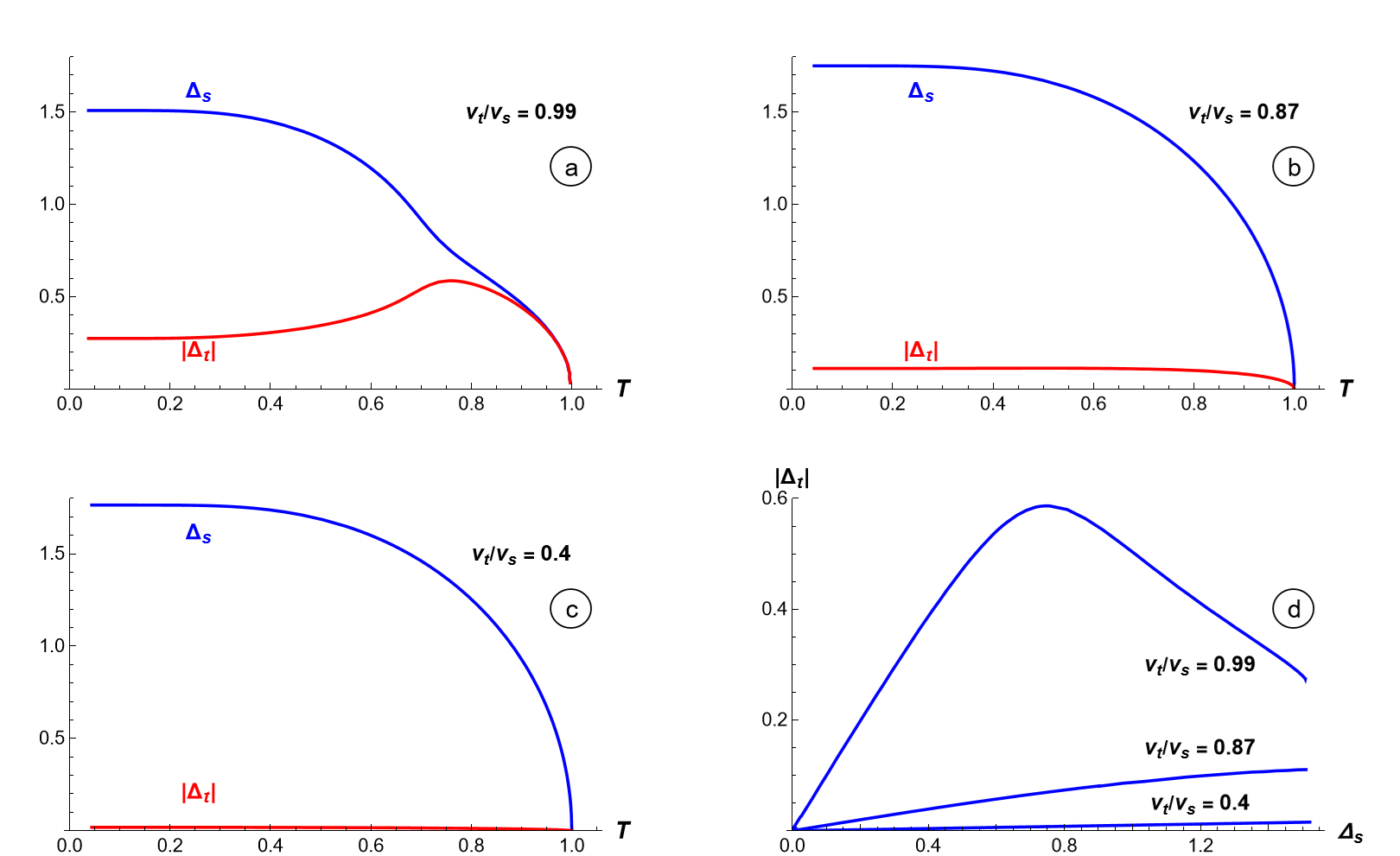}
    \caption{Figures a-c show dependences of order parameters $\Delta_{s}$ and $\Delta_{t}$ on temperature for different $\frac{v_{t}}{v_{s}}$ ratios, $\frac{\Delta_{\text{so}}}{E_F}=0.01$. Figure d shows relationship between order parameters in plane $(\Delta_{s},\Delta_{t})$.}
    \label{OPSD}
\end{figure*}

Equations \eqref{SelfCons} can be solved using Newton's method. The temperature dependences of $\Delta_{s}$ and $\Delta_{t}$ are shown in Fig. \ref{OPSD}. All quantities are measured in units of the overall critical temperature $T_{c,s}$. The figures also show that the presence of a triplet parameter suppresses the singlet parameter. %This behavior is probably caused by competition between the two states. The larger an order parameter becomes, the more strongly the corresponding pairing channel dominates among electrons. 
For this case, we also calculated the trajectory of the minimum of the free energy $F$ which showed that the relationship between order parameters is now non-trivial.

%\begin{figure*}
%    \centering
%    \includegraphics[width=0.95\textwidth]{OP.png}
%    \caption{Dependence of order parameters $\Delta_{s}$ (blue lines) and $\Delta_{t}$ (red lines) on temperature $T$ in units of $T_{c}$.}
%    \label{SelfConsNum}
%\end{figure*}
%The dependences of the superconducting density on temperature for different ratios of order parameters are shown in the figure \eqref{Dens}.
%\begin{figure}
%    \includegraphics[width=0.45\textwidth]{SD.png}
%    \caption{Dependence of superconducting density $\frac{n_{s}}{n_{s,0}}$ on temperature $T$ in units of $T_{c}$.}
%    \label{Dens}
%\end{figure}

It follows from the mean-field equations that the order parameters are not independent. Indeed, if one parameter is set at a given temperature, then the second one is uniquely determined. This means that, owing to this coupling through mean-field equations, the system have only one "common" order parameter $\Delta_{s}+\Delta_{t}\widetilde{\gamma}_{\boldsymbol{p}}$. Accordingly, the electron condensate is described by a one wave function that is a superposition of singlet and triplet components and therefore has no definite parity. This is how the $\Gamma-$subsystem model differs from a  superconductor with several independent bands, where system has several condensates and the order parameters of bands are weakly related

\section{Low energy action}\label{SD}

The action derived above allows us to describe the low-energy behavior of the Ising superconductor in the presence of an electromagnetic field. The mean-field equations describe only the saddle point of the action. The next step is to analyze the second-order terms in its expansion around this saddle point. Since the system is two-dimensional, fluctuations of the order parameters play an important role in its behavior \cite{Lar}. In particular, we aim to identify which of these fluctuations are low-energy and which are high-energy. Our calculations are performed at sufficiently low temperatures, where the superconducting state is stable. The analysis near the critical temperature was partially carried out in the works \cite{Khodas1,Khodas2}.

Let us discuss the choice of degrees of freedom under consideration. In conventional superconductors the amplitude and phase of singlet order parameter at low temperatures are well-defined quantities. This remains true for our system as well, since the singlet order parameter is larger than the triplet. In addition, the triplet order parameter is small in the order of $\frac{\Delta_{\text{so}}}{E_F}$. Therefore, it is more convenient to describe it in terms of its real and imaginary parts rather than its amplitude and phase, and to measure its phase relative to the phase of the singlet order parameter. 

\subsection{Superconducting density}

To simplify the calculations, we use the gauge-invariance of the action. Let us perform the following transformation of the fields:
\begin{equation}
    \psi\rightarrow\psi e^{i\frac{\theta}{2}},\ \psi^{+}\rightarrow\psi^{+} e^{-i\frac{\theta}{2}},
\end{equation} or, equivalently, perform a corresponding unitary transformation of the matrix under Tr in \eqref{EA1}. Here $\theta$ is the phase of the singlet order parameter. After this procedure $\Delta_{s}$ can be considered as real and the potentials $\boldsymbol{A}$ and $\phi$ are replaced by gauge-invariant combinations:
\begin{equation}
    \boldsymbol{A}_{}\rightarrow\boldsymbol{A}_{}-\frac{1}{2e}\nabla_{\boldsymbol{r}}\theta_{},\ \phi_{}\rightarrow\phi_{}+\frac{1}{2e}\partial_{\tau}\theta_{}.
    \label{GIQ}
\end{equation}

In the low-frequency and long-wavelength limit $\nabla_{\boldsymbol{r}}\theta_{}$, $\partial_{\tau}\theta_{}$ are small. Considering $A$ also as perturbation, we can expand the action into a series of combinations \eqref{GIQ} to find the response of the system. For further convenience, we introduce the Green's function $\mathcal{G}_{}\left(x\right)$, which is defined as the solution of the equation
\begin{equation}
    \left(\mathcal{G}_{0}^{-1}-\boldsymbol{\Delta}_{}\right)\mathcal{G}_{}\left(x\right)=\delta\left(x\right).
\end{equation}
Next, we represent the operator $-\mathcal{G}_{0}^{-1}$ as:
\begin{equation}
    -\mathcal{G}_{0}^{-1}\left(A\right)=-\mathcal{G}_{0}^{-1}\left(0\right)+\mathcal{V}\left(A\right)
\end{equation}
where $\mathcal{V}$ is a small perturbation which have the dependency on $A$. Let us expand the logarithm with respect to this perturbation. Up to second order in $A$:
\begin{equation}
    -\ln\left(-\mathcal{G}_{0}^{-1}+\boldsymbol{\Delta}\right)\approx\ln\left(-\mathcal{G}\right)+\mathcal{V}\mathcal{G}+\frac{1}{2}\mathcal{V}\mathcal{G}\mathcal{V}\mathcal{G}.
\end{equation}
The trace of each term can be calculated by known methods \cite{Zaikin,Altland}. As a result:
\[
    S_{\text{eff}}\left(\Delta,\Delta^{+},A\right)=\int dx\left(\frac{\left|\Delta_{s}\right|^{2}}{2v_{s}}+\frac{\left|\Delta_{t}\right|^{2}}{2v_{t}}\right)
\]
\[
    -\frac{1}{2}\mathrm{Tr}\ln\left(-\mathcal{G}_{0}^{-1}+\boldsymbol{\Delta}_{}\right)+\int dx\left(\frac{n_{s}}{2m}\left(e\boldsymbol{A}_{}-\frac{1}{2}\nabla_{\boldsymbol{r}}\theta_{}\right)^{2}\right.
\]
\begin{equation}
    \left.+\frac{1}{2}\zeta\left(\phi_{}+\frac{1}{2e}\partial_{\tau}\theta_{}\right)^{2}\right)+\ldots.
    \label{EA}
\end{equation}
where 
\[
    \zeta=2e^{2}\int\frac{d\boldsymbol{p}}{\left(2\pi\right)^{2}}\left(\frac{\left|\Delta_{s}+\Delta_{t}\widetilde{\gamma}_{\boldsymbol{p}}\right|^{2}}{2E_{\boldsymbol{p}}^{3}}\left(1-2f\left(E_{\boldsymbol{p}}\right)\right)\right.
\]
\begin{equation}
    \left.-\frac{\left(\xi_{\boldsymbol{p}}+\gamma_{\boldsymbol{p}}\right)^{2}}{E_{\boldsymbol{p}}^{2}}\frac{\partial f}{\partial E_{\boldsymbol{p}}}\right)\approx2e^{2}N_{0}.
    \label{zeta}
\end{equation}
where $E_{\boldsymbol{p}}=\sqrt{\left(\xi_{\boldsymbol{p}}+\gamma_{\boldsymbol{p}}\right)^{2}+\left|\Delta_{s}+\Delta_{t}\widetilde{\gamma}_{\boldsymbol{p}}\right|^{2}}$, $f\left(E\right)=\frac{1}{e^{\beta E} +1}$ is Fermi distribution. Integral \eqref{zeta} is calculated at low temperatures and under the assumption that the Fermi energy is the largest parameter of the system. Note that, when the external environment is taken into account, this coefficient is renormalized by the Coulomb interaction and, in general, ceases to be constant. In addition, the expansion \eqref{EA} contains terms involving gradients of the vector potential $\boldsymbol{A}$ from triplets. However,
since we are interested in the low-energy part of the action, which corresponding frequencies smaller than the superconducting gap and wave vectors smaller than the inverse coherence length, in the second order of perturbations, we neglect such effects. There is no linear term in $\phi_{}+\frac{1}{2e}\partial_{\tau}\theta_{}$ due to the electroneutrality of the system. 

\begin{figure}
    \includegraphics[width=0.48\textwidth]{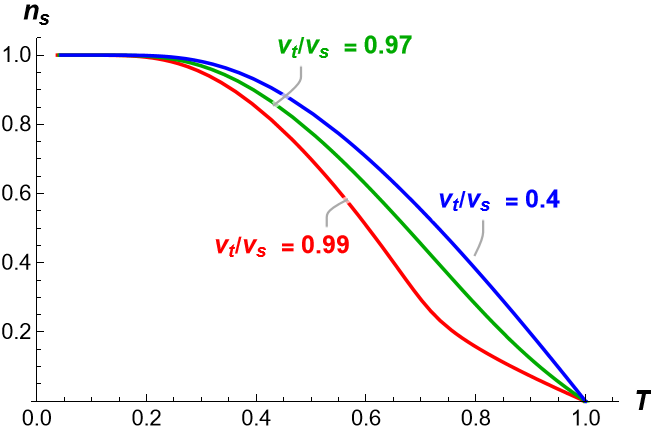}
    \caption{Dependence of superconducting density on temperature for different $\frac{v_{t}}{v_{s}}$ ratios.}
    \label{ns}
\end{figure}

The coefficient of the term quadratic in $\boldsymbol{A}$ determines the superconducting density, the fraction of electrons that has condensed into the superconducting condensate, whose order parameter is $\Delta_{s}+\Delta_{t}\widetilde{\gamma}_{\boldsymbol{p}}$. It is given by the expression:
\begin{equation}
    n_{s}\left(T\right)=n_{s,0}+\frac{2}{m}\int\frac{d\boldsymbol{p}}{\left(2\pi\right)^{2}}\left(1-3\sqrt{2}\frac{p_{1}}{p_{F}}\frac{\Delta_{\text{so}}}{E_F}\right)^{2}p_{2}^{2}\frac{\partial f}{\partial E_{\boldsymbol{p}}}.
    \label{ns(T)}
\end{equation}
%This expression can also be found from linear-response theory, as a coefficient in the linear term in the relation between the current and the vector potential:
%\begin{equation}
%    \boldsymbol{j}=-\frac{\delta H}{\delta\boldsymbol{A}_{}}.
%\end{equation}
We also got the same expression from calculating the linear response. Formula \eqref{ns(T)} gives another indication that the electrons form a single condensate with a single order parameter, rather than separate condensates of singlet and triplet pairs. The temperature dependence of $n_{s}$ is shown in Fig. \ref{ns}. The figure shows that triplet pairing suppresses the superfluid density. An inflection point becomes clearly visible when the pairing coupling constants are sufficiently close. Its appearance is likely related to the nonmonotonic temperature dependence of the triplet order parameter. For example, at $v_t=0.99v_s$ it initially increases as $T$ decreases, reaches a maximum, and then gradually decreases to its zero-temperature value (see fig. \ref{OPSD}a).

\subsection{Collective modes}\label{F}

A lot of information about the physics of a superconducting system is provided by its collective modes \cite{Altland}. If their energies lie below the quasiparticle excitation gap, they can be observed experimentally, for example, by Raman spectroscopy or STM methods. As was found earlier, the mean-field value of the triplet order parameter $\Delta_{t}$ is small in $\frac{\Delta_{\text{so}}}{E_F}$. But fluctuations of it are still exist. Therefore, in addition to the Bogoliubov-Anderson (fluctuations of the phase of the singlet order parameter $\theta$) and Higgs mode (fluctuations of the magnitude of singlet order parameter) \cite{Zaikin}, two more modes should be present in superconductor and they can contribute to the low-energy physics of the system. We found that the first mode is a Higgs-like mode, and the second new mode is a Bardasis-Schrieffer-like mode \cite{BardSch}.  

In the first step, we find the Bogoliubov-Anderson mode. By integrating out the scalar potential $\phi$ and removing all the average values by a shift of the fields, we obtain a term describing the Gaussian fluctuations of the singlet phase:
\begin{equation}
    S_{\text{}BA}=\frac{1}{2}\sum_q D_{BA}\left(q\right)\left|\theta_{q}\right|^{2}%+\ldots
    \label{EAGM}
\end{equation}
where $q=\left(\boldsymbol{q},\Omega_{m}\right)$,
\begin{equation}
    D_{BA}\left(q\right)=\left(N_{0}\frac{I_{\boldsymbol{q}}}{\zeta+I_{\boldsymbol{q}}}\Omega_{m}^{2}+\frac{n_{s}}{2m}\boldsymbol{q}^{2}\right),
\end{equation}
$\theta_{q}$ is the Fourier component of the singlet phase. $I_{\boldsymbol{q}}$ is the Fourier component of screening kernel $I\left(\boldsymbol{x}-\boldsymbol{y}\right)$.

The dispersion of Bogoliubov-Anderson mode $\Omega_{BA}\left(\boldsymbol{q}\right)$ is:
\begin{equation}
    \Omega_{BA}\left(\boldsymbol{q}\right)=eq\sqrt{\frac{n_{s}}{m I_{\boldsymbol{q}}}}\left(1+\frac{I_{\boldsymbol{q}}}{4e^{2}N_{0}}\right).
\end{equation}
If the Coulomb interaction is well screened, then the mode has the sound dispersion law $\Omega_{BA}\left(\boldsymbol{q}\right)\sim \left|\boldsymbol{q}\right|$. Otherwise, $\Omega_{BA}\left(\boldsymbol{q}\right)\sim\sqrt{\left|\boldsymbol{q}\right|}$. It should be noted that only the Bogoliubov-Anderson mode is strongly influenced by fluctuations of scalar potential \eqref{SEM} \cite{Semenov}. This can be understood by the fact that the common phase enters the gauge-invariant combinations, unlike other fluctuating variables. The remaining modes couple to the scalar potential in higher orders. So Bogoliubov-Anderson mode should strongly interact with the subsystem $K^{\pm}$ through electromagnetic field. The other modes, in particular the Bardasis-Schrieffer-like mode, are less affected by the coupling between the subsystems.

To find the dispersions of the other collective modes, we continue to expand the action in fluctuations of the order parameters about their mean-field values. Even if the mean field value of the triplet order parameter is zero, its fluctuations must be present in the system. This allows us to use the \eqref{approx} approximation to simplify calculations. Following the same procedure as in subsection A and using the mean-field equations, we obtain the remaining terms of the action of Gaussian fluctuations of degrees of freedom of order parameters:
\[
    S_{\text{Gauss}}^{\Delta}=\frac{1}{2}\sum_{q}\left( D_{BA}\left(q\right)\left|\theta_{q}\right|^{2}+D_{s}\left(q\right)\left|\delta\Delta_{s,q}\right|^{2}\right.
\]
\begin{equation}
    \left. +D_{t,r}\left(q\right)\left|\delta\Delta_{t,q}^{\Re}\right|^{2}+D_{t,i}\left(q\right)\left|\delta\Delta_{t,q}^{\Im}\right|^{2}\right)%+\ldots,
\end{equation}
where $\delta\Delta_{s,q}$ is the Fourier component of deviation of singlet order parameter from its mean-field value, $\delta\Delta_{t,q}^{\Re}$, $\delta\Delta_{t,q}^{\Im}$ are the Fourier components of deviations of real and imaginary parts of triplet order parameter from its mean-field value%, all other terms are indicated by a colon 
. Here:
\begin{equation}
    D_{s}\left(q\right)= 2T\sum_{p}\frac{\left(\xi_{\boldsymbol{p}}+\gamma_{\boldsymbol{p}}\right)^{2}\left(\omega_{n}\left(\omega_{n}+\Omega_{m}\right)+E_{+}E_{-}\right)}{E_{\boldsymbol{p}}^{2}\left(\omega_{n}^{2}+E_{-}^{2}\right)\left(\left(\omega_{n}+\Omega_{m}\right)^{2}+E_{+}^{2}\right)}-\frac{1}{v_{s}}
\end{equation}
\begin{equation}
    D_{t,r}\left(q\right)= 2T\sum_{p}\frac{\left(\xi_{\boldsymbol{p}}+\gamma_{\boldsymbol{p}}\right)^{2}\left(\omega_{n}\left(\omega_{n}+\Omega_{m}\right)+E_{+}E_{-}\right)}{E_{\boldsymbol{p}}^{2}\left(\omega_{n}^{2}+E_{-}^{2}\right)\left(\left(\omega_{n}+\Omega_{m}\right)^{2}+E_{+}^{2}\right)}-\frac{1}{v_{t}}
\end{equation}
\begin{equation}
    D_{t,i}\left(q\right)= 2T\sum_{p}\frac{\omega_{n}\left(\omega_{n}+\Omega_{m}\right)+E_{+}E_{-}}{\left(\omega_{n}^{2}+E_{-}^{2}\right)\left(\left(\omega_{n}+\Omega_{m}\right)^{2}+E_{+}^{2}\right)}-\frac{1}{v_{t}}
\end{equation}
where $E_{\boldsymbol{p}}=\sqrt{\left(\xi_{\boldsymbol{p}}+\gamma_{\boldsymbol{p}}\right)^{2}+\left|\Delta_{s}\right|^{2}}$, $E_{\pm}=\sqrt{\left(\xi_{\boldsymbol{p\pm\frac{\boldsymbol{q}}{2}}}+\gamma_{\boldsymbol{p\pm\frac{\boldsymbol{q}}{2}}}\right)^{2}+\left|\Delta_{s}\right|^{2}}$. Note that we did not take into account the mixing of modes among themselves, since it occurs in higher orders.

We see that fluctuations can be divided into "longitudinal" and "transverse" fluctuations. The first ones are fluctuations of $\delta\Delta_{s,q}$ and $\delta\Delta_{t,q}^{\Re}$, which affect only the real part of the "common" order parameter $\Delta_{s}+\Delta_{t}\widetilde{\gamma}_{\boldsymbol{p}}$. "Transverse" fluctuations of $\delta\Delta_{t,q}^{\Im}$ affect only imaginary part of $\Delta_{s}+\Delta_{t}\widetilde{\gamma}_{\boldsymbol{p}}$. 

Using similar to \cite{Brusov} calculations, we obtain that frequencies of the Higgs mode corresponding to fluctuations of the singlet amplitude and the Higgs mode corresponding to fluctuations of real part of triplet are larger than the superconducting gap $\sim\Delta_{s}$. But these methods are valid only if the frequency of the mode is small compare to superconducting gap, so a more accurate analysis is required, since the frequency may be close to the gap from above. The dispersion of Bardasis-Schrieffer-like mode $\Omega_{BS}\left(\boldsymbol{q}\right)$, corresponding to fluctuations of imaginary part of triplet is given by:
\begin{equation}
    \Omega_{BS}\left(\boldsymbol{q}\right)\approx\sqrt{\Omega_{BS,0}^{2}+2\Delta_{s}^{2}\xi^{2}q^{2}},
\end{equation}
where $\Omega_{BS,0}=\Delta_{s}\sqrt{\frac{2}{N_{0}}\left(\frac{1}{v_{t}}-\frac{1}{v_{s}}\right)}$, $\xi=\frac{v_{F}}{\Delta_{s}}$ is the superconducting correlation length. The value of $\frac{\Omega_{BS}\left(\boldsymbol{q}\right)}{\Delta_{s}}$ less than $1$ if the coupling constants are close enough to $0<\sqrt{\frac{2}{N_{0}}\left(\frac{1}{v_{t}}-\frac{1}{v_{s}}\right)}\ll1$. But the triplet order parameter must also be small compared with the singlet one: $\left|\frac{\Delta_{t}}{\Delta_{s}}\right|\ll 1$ \eqref{T/S}. Consequently, for the calculations to be valid, both of the following conditions must be satisfied: $\frac{3}{2}\frac{\Delta_{\mathrm{so}}}{E_{F}}\ll\frac{v_{s}-v_{t}}{v_{t}}\lesssim\frac{N_{0}v_{s}}{2}$.

The presence of a small non-zero mean-field triplet component deforms the curve in the $(\Delta_s,\Delta_t)$ plane (see Fig. \ref{OPSD}(d)), but it does not qualitatively change the physics. Fluctuations, as before, can be divided into two parts.  There are longitudinal fluctuations that occur "along" the line, and there are transverse fluctuations that run "orthogonal" it.

The same modes can also appear from fluctuations of triplets with nonzero spin projection, however, due to the smallness of their coupling constants, we assume frequencies of these modes must lie well above the gap.

\section{Discussion}\label{D}

In this paper, we obtain a low-energy effective action of $\Gamma$-subsystem of an Ising superconductor. The singlet and triplet interactions are assumed to be local. As a result, action 
\begin{equation}
    \begin{split}
    S_{\text{eff}}=
    & \int dx\frac{n_{s}}{8m}\left(\nabla_{\boldsymbol{r}}\theta-2e\boldsymbol{A}\right)^{2}
    \\
    &\quad
        +\frac{1}{2}\int d\left(x,x^{\prime}\right)\Big(\partial_{\tau}\theta\left(x\right)K\left(x-x^{\prime}\right)\partial_{\tau}\theta\left(x^{\prime}\right)
    \\
    &\quad\quad\quad\quad\quad
        +\delta\Delta_{t,x}^{\Im}D_{t,i}\left(x-x^{\prime}\right)\delta\Delta_{t,x^{\prime}}^{\Im}\Big)
    \end{split}
\end{equation}
is suitable for describing weakly inhomogeneous states and low energy dynamics of the system. Here:
\begin{equation}
    K\left(x-x^{\prime}\right)=\sum_{q}\frac{\zeta}{4e^{2}}\frac{I_{\boldsymbol{q}}}{\zeta+I_{\boldsymbol{q}}}e^{iq\left(x-x^{\prime}\right)}
\end{equation}
\begin{equation}
    D_{t,i}\left(x-x^{\prime}\right)=\sum_{q}D_{t,i}\left(q\right)e^{iq\left(x-x^{\prime}\right)}
\end{equation}

The absence of an inversion center allows singlet and triplet pairing to coexist. Since we consider the simplest model, it suffices to take the singlet interaction to be momentum-independent. This form automatically satisfies the requirement of gauge invariance and the symmetries of the 
$D_{3h}$ group. For triplet interaction these requirements lead to a dependence on the gradients of the vector potential $\boldsymbol{A}$, even in the simplest model. In general, these gradient terms can manifest themselves in the response of the system. However, the specific form of this dependence is such that it vanishes for a constant vector potential $\boldsymbol{A}$ or a constant magnetic field.

Further, the mean-field equations couple two order parameters. As a result, although two different pairing channels are present in the system, the electron condensate is characterized by a single "common order parameter". A mixed singlet-triplet superconducting state arises, described by a single wave function of indefinite parity, which is a linear combination of the singlet and the triplet $\Delta_{s}+\Delta_{t}\widetilde{\gamma}_{\boldsymbol{p}}$. However, analysis of these equations shows that if the coupling constant $v_{t}$ is not small or even close to $v_{s}$, the triplet order parameter in the resulting state is small compared with the singlet one, provided that $\frac{3}{2}\frac{\Delta_{\text{so}}}{E_{F}}\ll\frac{v_{s}-v_{t}}{v_{t}}$. In the simplest approximation \eqref{approx}, the triplet order parameter is exactly zero.

The presence of a small triplet order parameter is not the only one feature of the resulting superconducting state. %As mentioned earlier, another distinguishing feature is a different response of the system, caused by the coupling between the electromagnetic field and the triplet interaction. In addition, 
Due to the presence of triplet pairing, fluctuations arise that persist even if $\Delta_{t}=0$. In turn, they give rise to two collective modes, corresponding to fluctuations of the real and imaginary parts of the order parameter.

Analysis of the effective action shows that the behavior at low frequencies, long wavelengths, and low temperatures is determined by two collective modes. Frequencies of the other modes lie above the superconducting gap; however, our calculations do not allow us to determine how far above it they lie, nor how quickly they decay. The first low energy mode is the Bogoliubov-Anderson mode, associated with phase fluctuations of the singlet order parameter. The second is the Bardasis–Schrieffe-like mode, associated with fluctuations of the imaginary part of the triplet order parameter. If the coupling constants are close and the spin-orbit coupling enough small compare with Fermi energy, $\frac{3}{2}\frac{\Delta_{\mathrm{so}}}{E_{F}}\ll\frac{v_{s}-v_{t}}{v_{t}}\lesssim\frac{N_{0}v_{s}}{2}$, the frequency of the second mode lies below the superconducting gap $\sim\Delta_s$, and the mode can manifest itself, for example, as a resonance in Raman spectroscopy \cite{BSRaman}. However, even if the mode frequency lies above the gap, whether it can be observed depends on how quickly it decays. In addition, as mentioned above in \eqref{F}, the Bardasis–Schrieffer-like mode depends weakly on the electromagnetic field. Consequently, it is not as strongly coupled to the $K^{\pm}$ subsystem as the Bogoliubov–Anderson mode. Collective modes in a monolayer of $\text{NbSe}_2$ have been observed previously \cite{OCM}. In \cite{PhysRevB.90.104507}, it is also suggested that triplets affect the spin–lattice relaxation time.

Note that our calculations can be relevant to some other two-dimensional superconducting structures with a $\Gamma$ valley whose trigonal symmetry is induced by spin–orbit coupling. Such systems can potentially be obtained by liquid gating or deformation, as described in detail in Section \eqref{IS}. However, the absence of inversion symmetry can also arise in other ways. Some rhombohedral $n$-layer graphene (RnG) have a Fermi surface with trigonal warping. These consist of several graphene monolayers stacked with a specific relative orientation. A similar mechanism for the emergence of collective modes was considered in \cite{TW}. In it, the authors showed that Fermi surface warping in a single-band superconductor can make the Bardasis–Schrieffer-like mode visible in the longitudinal and Hall optical responses. Thus, a lot of various techniques of manipulating monolayers (sandwich folding, stretching, pressure, etc.), developed recently, can help create the conditions required for such collective physics. The same can be said about three-dimensional non-centrosymmetric materials, since these modes can also be observed in them.

Since Ising superconductor has a non-trivial band structure, this leads to rich physics in system. %The question arises as to how subsystems interact with each other, and how many collective degrees of freedom the superconductor actually has. 
In \cite{Semenov}, it was shown that the $K^{\pm}$ subsystem has two decoupled order parameters and, accordingly, two electron condensates when the coupling constants are equal. Their phases can fluctuate independently, which gives rise to Leggett and Goldstone or Bogoliubov-Anderson modes. In the $\Gamma$ subsystem, there is a single "common order parameter" for all electrons. However, its components fluctuate separately. The low-energy dynamics is determined by the Bogoliubov–Anderson and Bardasis–Schrieffer-like modes.

When the two subsystems are independent, they also have different critical temperatures. Since the system is two-dimensional, the phase transition is of the Berezinskii–Kosterlitz–Thouless (BKT) type. The transition temperatures are given by $T_{\mathrm{BKT},\alpha}=\frac{\pi}{2m}n_{s,\alpha}$, where $n_{s,\alpha}$ is the superfluid density of subsystem $\alpha$. Since $E_F$ is very large compare to critical temperatures, in 2D BKT temperature is close to the temperature obtained in the BCS model \cite{Lar}. According to DFT calculations, the transition temperatures $T_{\Gamma}$ and $T_{K^{\pm}}$ are related as $\frac{T_{\Gamma}}{T_{K^{\pm}}}\sim 0.1$ \cite{Mazin3}. In reality, however, the transitions in the $\Gamma$ and $K^{\pm}$ subsystems are not independent, since the subsystems are coupled by impurity scattering, pairing mechanisms \cite{Mazin3} and plasmon exchange \cite{Semenov}. The presence of interaction between subsystems can also leads to the Andreev-Bashkin effect, when the movement of a superfluid liquid is accompanied by the transfer of both components of the mixture \cite{AB}. Accordingly, vortices of one subsystem interact with vortices of the other. However, a detailed analysis of these effects lies beyond the scope of this work and requires a separate study. %This effect is encoded in the off-diagonal superfluid density $\rho_{AB}$ of two subsystems $A$ and $B$. %Such two-component superfluids can arise, for example, in ultracold atomic systems \cite{KoichiroFurutani}. 
The behavior of vortices in such a two-component BKT-type superfluid is considered in the article \cite{ABS} and is of interest in applications to Ising superconductors. BKT transitions in systems with several order parameters have also been considered in work \cite{BKTtripl}.

In the end, the question remains: what role does the $\Gamma$ subsystem play? As we noted earlier, there are many ways in which it interacts with the rest of the system. For these reasons, the $K^{\pm}$ valleys cannot be considered separately from it. Moreover, the $\Gamma$ subsystem may also be of interest in its own right because of its noncentrosymmetric physics. We have shown that the presence of a triplet pairing channel can potentially manifest itself as new collective modes of the system. This is possible even if the triplet order parameter vanishes in the mean-field approximation.

\section{Acknowledgments}
We express our gratitude to A.S. Melnikov for valuable advice and discussion of this problem, A.S. Osin for help with the analysis of mean-field equations and M.M. Glazov for his help in finding some articles.

A.G. Semenov acknowledges the support of the BASIS Foundation.

\section{Conflict of interest}
The authors declare that they have no conflict of interest.

\bibliography{NL_response}
%\printbibliography

%\subsection{Ward identities}

%\onecolumngrid
%\twocolumngrid
\end{document}